\documentclass[10pt,a4paper,twocolumn]{article}
\usepackage[a4paper,textwidth=17.9cm,columnsep=0.7cm,top=2.0cm,bottom=2.2cm]{geometry}
\usepackage[T1]{fontenc}
\usepackage{lmodern}
\usepackage{amsmath,amssymb}
\usepackage{booktabs,array}
\usepackage{graphicx}
\usepackage{xcolor}
\usepackage{url}
\usepackage{hyperref}
\usepackage{tikz}
\usetikzlibrary{arrows.meta,positioning}
\usepackage[numbers,square,sort&compress]{natbib}
\usepackage{authblk}
\usepackage[switch]{lineno}
\usepackage{cuted}
\usepackage[font=small,labelfont=bf]{caption}
\RequirePackage[export]{adjustbox}

\newenvironment{widetext}{}{}
\let\compatincludegraphics\includegraphics
\renewcommand{\includegraphics}[2][]{\compatincludegraphics[max width=\linewidth,#1]{#2}}

\newcommand{\fcut}{f_{\rm cut}}
\newcommand{\rcut}{r_{\rm cut}}
\newcommand{\NNemb}{\Theta_{\rm emb}}
\newcommand{\NNang}{\Theta_{\rm ang}}

\newcommand{\muB}{\mu_{\rm B}}

\newcolumntype{L}[1]{>{\raggedright\arraybackslash}p{#1}}

\renewenvironment{abstract}{\begin{center}\begin{minipage}{0.86\textwidth}\small\noindent\textbf{Abstract.}\ }{\end{minipage}\end{center}\vspace{0.6em}}

\title{A machine-learned embedded-atom potential with spin-dependent angular terms for magnetostructural transformations}
\author[1,2,3]{Felipe Hawthorne}
\author[1,2]{Cristiano Francisco Woellner}
\author[3,$\ast$]{Ronaldo Rodrigues Pel\'a}
\affil[1]{Federal University of Paran\'{a}, Curitiba, Brazil}
\affil[2]{Interdisciplinary Center for Science, Technology, and Innovation
          (CICTI), Federal University of Paran\'{a}, Curitiba, Brazil}
\affil[3]{Distributed Algorithm and Supercomputing Department, Zuse Institute Berlin (ZIB), Takustraße 7, 14195 Berlin, Germany}
\affil[$\ast$]{Corresponding author: ronaldo.rodrigues@zib.de}
\date{}

\begin{document}
\twocolumn[{\maketitle
\begin{abstract}
\noindent  Magnetic shape-memory and magnetocaloric Heusler alloys respond to a magnetic field through a martensitic transformation coupled to their magnetic order. Simulating this coupling requires a molecular-dynamics model in which the spins can reorder as the atoms move. Most machine-learning interatomic potentials, however, depend only on atomic positions and species. Here, we introduce SpinEAM, a machine-learning potential for collinear spins whose energy is the sum of four physically motivated contributions: an embedded-atom term, a Heisenberg exchange, and non-magnetic and magnetic angular interactions. In spin--lattice simulations, SpinEAM reproduces the coupled magnetic and martensitic transitions of Ni$_2$MnGa, with transition temperatures close to experiment. It also predicts a magnetocaloric candidate, Mn$_3$Ni$_3$Ga$_2$, to transform only with a small change of magnetization.
\end{abstract}
}]

Magnetic shape-memory and magnetocaloric Heusler alloys respond to a magnetic field through their crystal structure. These alloys typically undergo a martensitic transformation, a diffusionless structural change from a high-symmetry cubic phase (austenite) to a lower-symmetry phase (martensite). The martensite forms domains of different crystallographic orientation, called variants, which are separated by twin boundaries. In magnetic shape-memory alloys, a magnetic field can move these boundaries and thereby changes the shape of the sample by several percent~\cite{ullakko1996large}. Magnetocaloric alloys, in turn, change their temperature when a magnetic field is applied or removed~\cite{pecharsky1999magnetocaloric,franco2018magnetocaloric}. In these alloys, the field shifts the temperature of the martensitic transformation. The coupling also works in the opposite direction, since the transformation modifies the exchange interactions~\cite{krenke2005inverse}. Ni$_2$MnGa, the prototypical magnetic shape-memory alloy, orders ferromagnetically in its cubic phase and transforms into a martensite on cooling~\cite{webster1984magnetic}. Whether such an alloy remains cubic or becomes a martensite thus depends in part on how the magnetic energy varies with the arrangement of the neighboring atoms, and simulating it requires an energy model in which the spins can reorder as the atoms move.

Machine-learning interatomic potentials (MLIPs) can generally approach the accuracy of density functional theory (DFT) at a cost that scales linearly with the number of atoms~\cite{behler2007generalized,unke2021machine,deringer2021gaussian,hawthorne2025efficient}. In most of them, the energy is a sum of contributions that depend on the local atomic environment, i.e., the atomic positions and species of the neighboring atoms. For magnetic materials, however, spin degrees of freedom are usually not included explicitly~\cite{khazieva2025accuracy}. For example, Gruner et al. investigated the martensitic transformation of Ni$_2$MnGa using an MLIP trained only on ferromagnetic data~\cite{gruner2026modelling}. The calculated transformation temperature agrees with experiment, but such a model cannot yield the Curie temperature, which requires an explicit treatment of spin in the total energy. 

A few proposals have addressed this challenge. Eckhoff and Behler~\cite{eckhoff2021high} developed a neural network potential in which the sign of each collinear magnetic moment determines the neighbors entering the symmetry functions, obtaining the N\'eel temperature of MnO by combining molecular dynamics (MD) and Monte Carlo (MC) simulations. Magnetic moment-tensor potentials include the magnitude and direction of the moments in their radial functions, which allows moments to be relaxed together with the atomic positions, as shown for Fe, Fe--Al and CrN~\cite{novikov2022magnetic,kotykhov2023constrained,kotykhov2024fitting}. A third category, including deep potentials~\cite{yang2024deep}, equivariant networks~\cite{ho2026equivariant}, and graph neural networks~\cite{xu2025spin}, takes the magnetic moment vectors as input and has been used to calculate the Curie temperatures of cobalt~\cite{huang2025scalable} and iron~\cite{rinaldi2024non}. 

Here, we introduce SpinEAM, a magnetic MLIP with interpretable energy contributions inspired by Refs.~\cite{zhang2019embedded,pun2019physically,vita2024spline}. Its energy is expressed as a sum of four terms based on the embedded-atom method~\cite{daw1984embedded}, the Heisenberg exchange hamiltonian~\cite{heisenberg1928theorie}, and two angular contributions: one magnetic and one non-magnetic. SpinEAM can be applied to magnetic systems with collinear spins and trained on ferro- and antiferromagnetic configurations. 
\begin{figure*}[tp]
\centering
\includegraphics[width=1\linewidth]{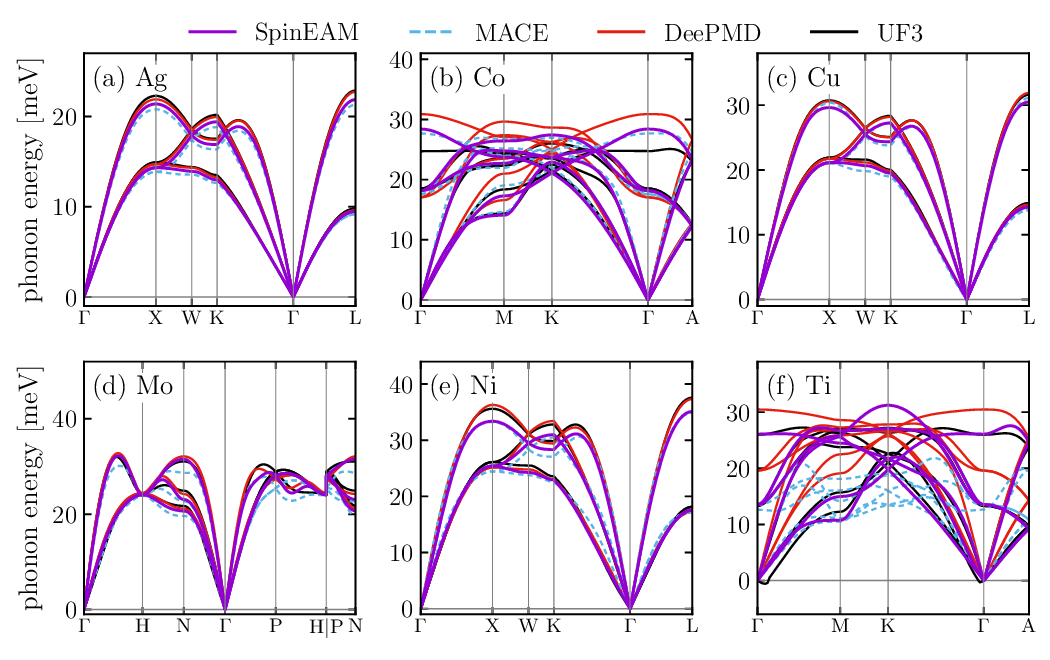}
\caption{Phonon dispersions of six elemental metals: (a) Ag, (b) Co, (c) Cu, (d) Mo, (e) Ni, (f) Ti, computed with SpinEAM  without magnetization (violet), MACE (dashed blue), DeePMD (red), and UF3 (black).}
\label{fig:elements}
\end{figure*}

\subsection*{Results and Discussion}\label{sec:results}

\paragraph*{SpinEAM}\label{sec:model}
Our method splits the total energy as
\begin{align}
E=E^{\text{EAM}}+E^{\text{ang,non-mag}}+E^{\text{ang,mag}}+E^{\text{H}}.
\label{eq:total}
\end{align}
The embedded-atom contribution $E^{\rm EAM}$ contains a pair term and an embedding energy in learned densities of the neighboring atoms~\cite{daw1984embedded,finnis1984simple}. 
The angular contributions, $E^{\text{ang,non-mag}}$  and $E^{\text{ang,mag}}$, are learned from a modified embedded-atom scheme~\cite{baskes1992modified}, taking, respectively, the non-magnetic and magnetic density of neighboring atoms together with the bond directions.
The Heisenberg term $E^{\rm H}$ couples the spin moments through a distance-dependent exchange~\cite{heisenberg1928theorie,ma2008large}. Two neural networks provide $E^{\text{EAM}}$, $E^{\text{ang,non-mag}}$, and $E^{\text{ang,mag}}$.

The spin of atom $i$ is described by a variable $\sigma_i$, which gives the direction of its magnetic moment along a common axis. In spin--lattice simulations, molecular dynamics at fixed spins alternates with Monte Carlo sweeps of the spins, as in Ref.~\cite{steneteg2012equation}, so the same energy orders the spins and moves the atoms.

\paragraph*{Consistency check on elemental metals}\label{sec:nospin}

As a consistency test for SpinEAM, we first computed phonon dispersions of six representative elements from the TM23 dataset~\cite{owen2024complexity}: Ag, Co, Cu, Mo, Ni, and Ti.
Magnetism was not included in the dataset, so only the first two terms of Eq. \eqref{eq:total} contribute.
Figure~\ref{fig:elements} compares the dispersions obtained with SpinEAM, the deep potential (DeePMD)~\cite{zhang2018deep} and ultra-fast force field (UF3)~\cite{xie2023ultrafast}, all fitted to the same data, together with the foundational model MACE-MPA-0 (hereafter MACE)~\cite{batatia2022mace,batatia2024foundation}, used as distributed without fine-tuning. The four dispersions lie close together for Ag, Cu, Mo and Ni. For Co, SpinEAM is close to MACE, whereas DeePMD and UF3 differ in the optical branches. For Ti, the four models deviate more from one another, with MACE giving the lowest frequencies. 

Comparing the errors of the three fitted potentials on the configurations that were held out of the fit (Supplementary Note~1), SpinEAM is more accurate than DeePMD in both forces and energies for all six elements. Compared with UF3, SpinEAM gives more accurate forces for Co, Mo, Ni and Ti. UF3 gives more accurate energies for every element except Co. MACE was not fitted to these data and is therefore not part of this comparison.

\paragraph*{Mn$_2$NiGa}\label{sec:wells}

Having validated SpinEAM on elemental metals, we now turn to the Mn--Ni--Ga ternary, for which SpinEAM was trained on a DFT dataset of 4,881 configurations with 2 to 16 atoms per cell. We start with Mn$_2$NiGa, a magnetic shape-memory alloy with an experimental martensitic transformation temperature of 270~K~\cite{liu2005martensitic}. Its cubic phase has a Heusler-type structure consisting of four face-centered cubic sublattices~\cite{brown2010atomic}. Mn and Ga each occupy one sublattice, and Mn and Ni share the remaining two equally. This mixed occupation scheme was modeled with a special quasirandom structure (SQS)~\cite{zunger1990special} of 1,024 atoms, a periodic cell that approximates a random distribution of Mn and Ni on the shared lattices. The Mn moments on the shared sublattices were set antiparallel to those of the Mn sublattice, as proposed for this alloy~\cite{liu2005martensitic}.

\begin{figure}[h]
\centering
\includegraphics[width=1\columnwidth]{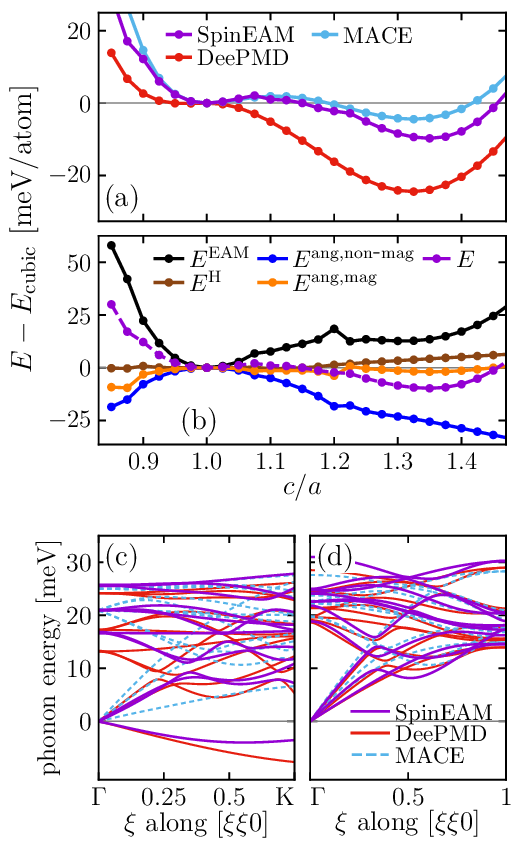}
\caption{Energetics and phonons of Mn$_2$NiGa. (a) Zero-temperature energy relative to the cubic phase as a function of the tetragonal distortion $c/a$, computed with SpinEAM (violet), DeePMD (red) and MACE (light blue). (b) Decomposition of the SpinEAM energy of panel (a), $E$, into the four terms of Eq.~(\ref{eq:total}). (c), (d) Phonon dispersions of the cubic phase and of the tetragonal martensite, respectively.}
\label{fig:mn2niga}
\end{figure}

Figure~\ref{fig:mn2niga}(a) shows the zero-temperature energy of Mn$_2$NiGa, relative to the cubic phase, as a function of the tetragonal distortion $c/a$, computed with SpinEAM (violet), DeePMD (red), and MACE (light blue). All three models predict a tetragonal phase energetically more favorable than the cubic one. The SpinEAM minimum lies 9.7~meV/atom below the cubic phase, at $c/a=1.35$, whereas the DeePMD and MACE minima lie 24.5 and 4.4~meV/atom below it, both at $c/a=1.33$. Compared to the experimental value of $c/a=1.23$~\cite{brown2010atomic}, all three minima are about 8--10\% too high .

With SpinEAM, the energy can be decomposed into four contributions, as given in Eq.~(\ref{eq:total}). Figure~\ref{fig:mn2niga}(b) presents each of them separately. At the minimum, relative to the cubic phase, the EAM energy $E^{\text{EAM}}$ (black) increases by 13.5~meV/atom, and the Heisenberg term $E^{\text{H}}$ (brown) by 4.2~meV/atom. In contrast, non-magnetic angular part $E^{\text{ang,non-mag}}$ (blue) decreases by 25.6~meV/atom, and its magnetic counterpart $E^{\text{ang,mag}}$ (orange) by 1.9~meV/atom. Thus, in SpinEAM, the energy gain of tetragonal Mn$_2$NiGa is driven by $E^{\text{ang,non-mag}}$, which more than offsets the increases in $E^{\text{EAM}}$ and $E^{\text{H}}$.

The phonon dispersions of the cubic phase were computed along the [$\xi\xi$0] direction, from $\Gamma$ to K ($\xi=0.75$, in units of $2\pi/a$), at the experimental lattice parameter of 5.937~\AA~\cite{brown2010atomic} [Fig.~\ref{fig:mn2niga}(c)]. To describe the paramagnetic state, the SpinEAM spins were taken from a Monte Carlo simulation at 900~K, where they are disordered. With SpinEAM and DeePMD, the lowest acoustic branch is imaginary along the whole path. With MACE, all frequencies are real. A DFT study of cubic Mn$_2$NiGa with ordered sublattices also found this branch imaginary, though up to $\xi=0.5$~\cite{paul2015first}.

Figure~\ref{fig:mn2niga}(d) presents the phonon dispersions of the tetragonal martensite at the experimental lattice parameters~\cite{brown2010atomic}, from $\Gamma$ to $\xi=1$, with the antiparallel Mn moments of panel (a). Here, all three models give real frequencies. SpinEAM and DeePMD thus describe a dynamically unstable cubic phase and a stable martensite, whereas MACE predicts both phases to be stable.

\paragraph*{Ni$_2$MnGa}\label{sec:wells}

We next consider Ni$_2$MnGa, one of the most prominent magnetic shape-memory alloys~\cite{ullakko1996large}. Its cubic phase has the same Heusler structure as Mn$_2$NiGa, except that Ni alone occupies the two sublattices shared by Mn and Ni in Mn$_2$NiGa. 

\begin{figure}[h]
\centering
\includegraphics[width=1\columnwidth]{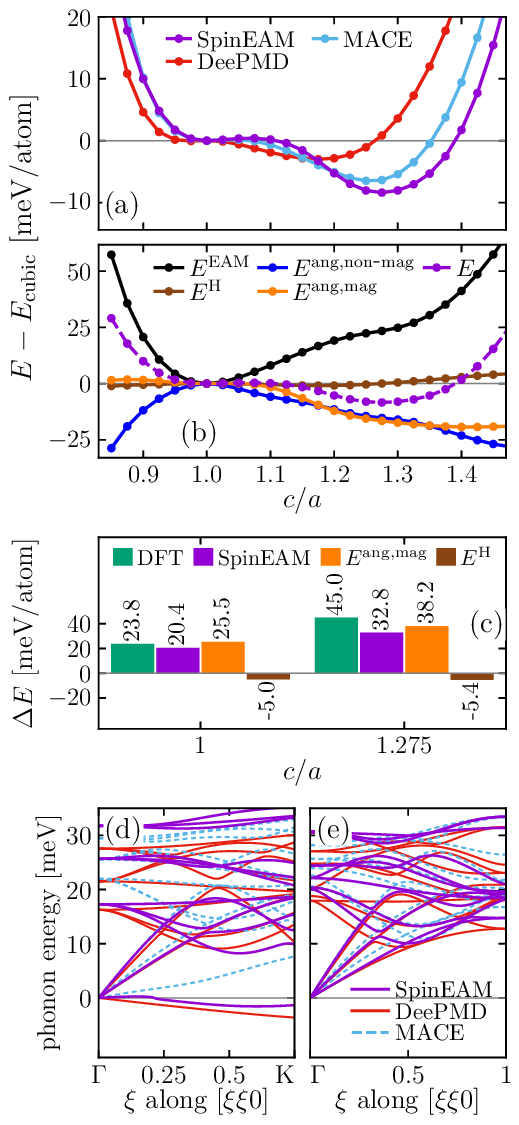}
\caption{Energetics and phonons of Ni$_2$MnGa. Panels (a), (b), (d) and (e) show the same quantities as panels (a)--(d) of Fig.~\ref{fig:mn2niga}, respectively, but for Ni$_2$MnGa. (c) Energy cost of reversing the Mn moments on alternate (001) planes, at $c/a=1$ and $c/a=1.275$.}
\label{fig:wells}
\end{figure}

As for Mn$_2$NiGa, the energy of ferromagnetic Ni$_2$MnGa relative to the cubic phase was calculated as a function of $c/a$ [Fig.~\ref{fig:wells}(a)]. With SpinEAM, the global minimum, which corresponds to the tetragonal martensite, lies 8.4~meV/atom below the cubic phase at $c/a=1.275$. MACE predicts a martensite 6.5~meV/atom below the cubic phase with $c/a=1.250$, and DeePMD one 3.0~meV/atom below it at $c/a=1.175$.
Compared to the experimental $c/a = 1.17$~\cite{martynov1992crystal}, DeePMD agrees the best, while MACE and SpinEAM overestimate it by 7 and 9\%, respectively (our DFT calculations give $c/a=1.265$, Supplementary Table~1).

The SpinEAM energy decomposition is depicted in Figure~\ref{fig:wells}(b). At the minimum, $E^{\text{EAM}}$ increases by 23.4~meV/atom relative to the cubic phase, whereas $E^{\text{H}}$ shows a negligible change. $E^{\text{ang,non-mag}}$ reduces by 15.3~meV/atom, and $E^{\text{ang,mag}}$ by 16.6~meV/atom. In contrast to Mn$_2$NiGa, both angular terms contribute approximately equally to the tetragonal minimum.

Figure~\ref{fig:wells}(c) shows the energy cost of reversing the Mn moments on alternate (001) planes for both the cubic and martensite phases. DFT calculations were also performed to assess the accuracy of SpinEAM. In DFT, the energy cost nearly doubles with the tetragonal distortion, increasing from 23.8~meV/atom in the cubic cell to 45.0~meV/atom at $c/a=1.275$. SpinEAM exhibits a similar trend, yielding 20.4 and 32.8~meV/atom, respectively. In SpinEAM, this cost primarily arises from $E^{\text{ang,mag}}$, whereas $E^{\text{H}}$ lowers it by approximately 5~meV/atom.

The phonon dispersions of the cubic phase were calculated along the $\Gamma$K direction, using the experimental lattice parameter of 5.82~\AA~\cite{webster1984magnetic,martynov1992crystal} [Fig.~\ref{fig:wells}(d)]. With SpinEAM, the lowest branch becomes imaginary starting from a point located at $\xi=0.22$ (in units of $2\pi/a$). This is the transverse acoustic branch whose softening was observed both in DFT calculations~\cite{gruner2026modelling} and in experiment~\cite{zheludev1995phonon}. DeePMD gives an imaginary branch along the entire path, whereas MACE yields only real frequencies. In the ferromagnetic tetragonal martensite, all three potentials yield only real frequencies [Fig.~\ref{fig:wells}(e)].

\paragraph*{Spin--lattice simulations of Ni$_2$MnGa}\label{sec:ramps}

Having characterized Mn$_2$NiGa and Ni$_2$MnGa at zero temperature, we now turn to finite temperature. We chose Ni$_2$MnGa due to its sharp martensitic transformation, with a measured thermal hysteresis below 4~K~\cite{brown2010atomic}. In Mn$_2$NiGa, by contrast, the measured hysteresis is 50~K~\cite{liu2005martensitic}, and the two phases coexist over a 90~K interval~\cite{brown2010atomic}.

Spin--lattice simulations were performed with SpinEAM for a cell of 1,024 atoms, cooling the cubic phase from 1000 to 80~K at a rate of 0.5~K/ps and then heating the formed martensite at the same rate. The same protocol was applied with DeePMD and MACE. Additionally, with SpinEAM, the cooling was repeated under a uniaxial tensile stress of 0.5~GPa, which has been shown experimentally to induce a tetragonal martensite in Ni$_2$MnGa~\cite{martynov1992crystal}, and the resulting tetragonal martensite (Fig.~\ref{fig:wells}(a)) was then heated.

\begin{figure}[!tbp]
\centering
\includegraphics[width=1\columnwidth]{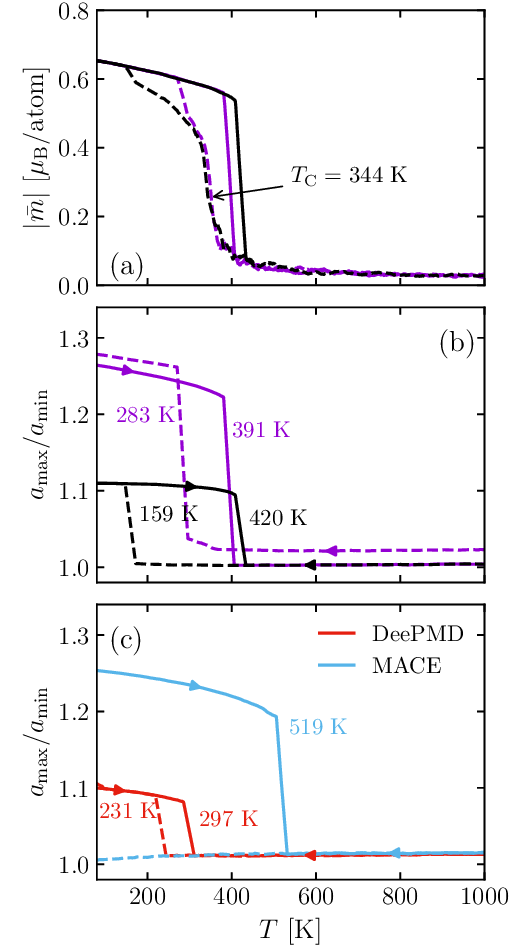}
\caption{Spin--lattice simulations of Ni$_2$MnGa. (a) Magnetization $|\bar{m}|$ and (b) ratio $a_{\max}/a_{\min}$ of the longest to the shortest cell edge obtained with SpinEAM without stress (black) and with a 0.5~GPa uniaxial tensile stress applied during cooling (violet). (c) $a_{\max}/a_{\min}$ obtained from spinless MD simulations with DeePMD (red) and MACE (light blue). Solid (dashed) lines correspond to heating (cooling). Panel (a) indicates the Curie temperature $T_{\mathrm{C}}$, while the temperatures in (b) and (c) mark the martensitic transitions.}
\label{fig:ramps}
\end{figure}

We first examine the magnetic order, which only SpinEAM describes, because DeePMD and MACE take no spin input. In Fig.~\ref{fig:ramps}(a), black lines show the magnetization of the cubic phase on cooling (dashed) and of its martensite on heating (solid), and violet lines show the cubic phase cooled under stress and the tetragonal martensite on heating. All results were obtained with SpinEAM. For the cubic phase cooled without stress, SpinEAM predicts a Curie temperature of $T_{\rm C}=344$~K, 9\% below the experimental value of 376~K~\cite{webster1984magnetic}.

Figure~\ref{fig:ramps}(b) presents the ratio between the longest and the shortest cell edge, $a_{\max}/a_{\min}$, obtained with SpinEAM. Without stress, the cubic phase transforms into a martensite at 159~K, 43~K below the experimental value of 202~K~\cite{webster1984magnetic}. On heating, this martensite returns to the cubic phase at 420~K. Under stress, the cubic phase transforms at 283~K into the tetragonal martensite, with $a_{\max}/a_{\min}$ of approximately 1.27, and, when heated, this tetragonal martensite returns to the cubic phase at 391~K. At these transformations, the magnetization of Fig.~\ref{fig:ramps}(a) changes abruptly, rising on cooling under stress and vanishing upon heating. 

The martensite obtained by cooling without stress has a smaller $a_{\max}/a_{\min}$ ratio than the tetragonal martensite: $1.11$ against 1.27. The reason is that it is twinned: it consists of layers, each one (011) plane thick, in which the long axis $c$ points alternately along two cubic axes. Averaged over these layers, the cell has two longer edges and one shorter edge. The martensite observed experimentally, which is modulated with a period of five atomic planes, has the same kind of cell, with a ratio of 1.06~\cite{martynov1992crystal}. SpinEAM predicts that this layering lowers the energy: at zero temperature, the twinned structure lies 3.8~meV/atom below the tetragonal martensite. 

To test how the transformation depends on the potential, the same cooling and heating protocols were applied to DeePMD and MACE, neither of which takes the spins as input. Their zero-temperature results already point to different behavior (Fig.~\ref{fig:wells}(d)): in the cubic phase, the lowest acoustic branch of DeePMD is imaginary along the whole path, whereas MACE gives only real frequencies.
Figure~\ref{fig:ramps}(c) shows $a_{\max}/a_{\min}$ obtained with these  MLIPs. With DeePMD, the cubic phase transforms at 231~K into a martensite with a ratio of about 1.10. Upon heating the tetragonal martensite, we note that it is not stable: already at 80~K, it changes into the twinned structure, which returns to the cubic phase at 297~K. With MACE, no phase transition was observed when cooling the cubic phase down to 80~K, the lowest temperature simulated. This stability is consistent with Fig.~\ref{fig:wells}(d), where MACE yields no imaginary frequency. The tetragonal martensite, when heated, returns to the cubic phase at 519~K.

\paragraph*{Testing a magnetocaloric candidate}\label{sec:mn3ni3ga2}

\begin{figure}[h]
\centering
\includegraphics[width=1\columnwidth]{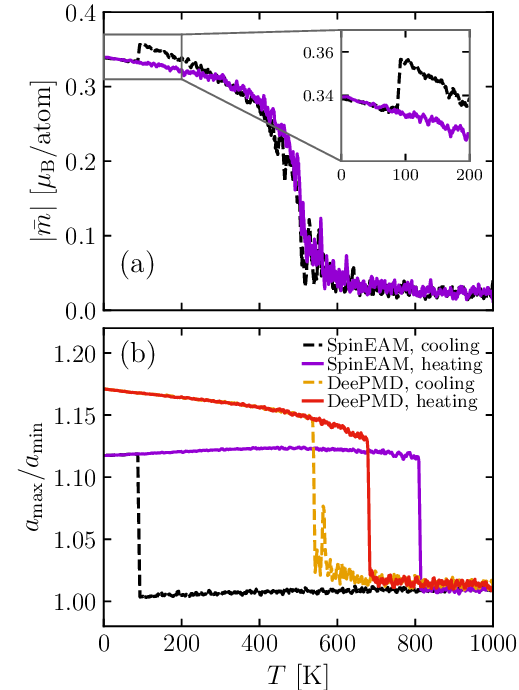}
\caption{Spin--lattice simulations of Mn$_3$Ni$_3$Ga$_2$. (a) Magnetization obtained with SpinEAM. Inset highlights the magnetization drop around $90{\rm K}$. (b) $a_{\max}/a_{\min}$ obtained with SpinEAM (black and violet) and DeePMD (orange and red). Solid (dashed) lines correspond to heating (cooling).}
\label{fig:mn3ni3ga2}
\end{figure}

As a last application, we used SpinEAM to test a magnetocaloric candidate. In a previous study, we identified compositions in the Mn--Ni--Ga system at which two magnetic orderings are close in energy, so that a transformation could change the magnetic order ~\cite{hawthorne2026orbital}. One of them is Mn$_3$Ni$_3$Ga$_2$, which was synthesized by Liu \textit{et al.}~\cite{liu2005martensitic}. Following the same cooling and heating protocol of last section, we carried out spin--lattice simulations using a cell generated with the SQS method. As assumed from Mn$_2$NiGa~\cite{brown2010atomic}, Mn and Ga each occupy one sublattice, and the Ni and Mn share the other two in the proportion 3:1. Figure~\ref{fig:mn3ni3ga2}(a) presents the magnetization obtained with SpinEAM, whereas panel (b) displays the ratio $a_{\max}/a_{\min}$ obtained with both SpinEAM and DeePMD.

The magnetization, only accessible with SpinEAM, is shown in Fig.~\ref{fig:mn3ni3ga2}(a). The cubic phase is paramagnetic at high temperatures and orders magnetically on cooling between 460 and 500~K, which agrees well with the measured Curie temperature of 445~K~\cite{liu2005martensitic}. Below this temperature, the moments of nearest-neighbor Mn atoms are antiparallel, indicating ferrimagnetic ordering. At 90~K, the magnetization drops by about 0.02~$\muB$/atom, i.e., 6\% of the 0.34~$\muB$/atom reached at low temperature. On heating, the magnetization follows nearly the same curve as on cooling.

Figure ~\ref{fig:mn3ni3ga2}(b) shows the ratio $a_{\max}/a_{\min}$ calculated using SpinEAM and DeepMD. Upon cooling the cubic phase, SpinEAM yields a transformation temperature of 90~K, at which a twinned martensite with $a_{\max}/a_{\min}=1.12$ emerges. Experimentally, this alloy was observed to transform near 30~K~\cite{liu2005martensitic}. On heating, the martensite reverts to the cubic phase at 812~K. With DeePMD, the transformation occurs near 540~K upon cooling and near 680~K upon heating. We note that the drop in magnetization highlighted in panel (a) coincides with the  transformation at 90~K. SpinEAM thus predicts that the cubic phase and the martensite Mn$_3$Ni$_3$Ga$_2$ differ only slightly in magnetization, which corresponds to a small magnetocaloric effect. 



\subsection*{Methods}\label{sec:methods}

\paragraph*{Model}\label{sec:details}
Every term in Eq.~(\ref{eq:total}), where the energy is decomposed, is a sum over the neighbors $j$ of atom $i$ within a cutoff radius $\rcut$, weighted by the cutoff function $\fcut(r_{ij})$ of Ref.~\cite{behler2007generalized}. All radial functions in the model are constructed based on the framework of Refs.~\cite{klicpera2020directional,schutt2021equivariant} with learned coefficients. 

Each element $Z$ has a vector of learned parameters, $\vec h_Z$, which determines these coefficients~\cite{xie2018crystal,schutt2018schnet}. The pair term of $E^{\rm EAM}$ includes a Born--Mayer repulsion~\cite{born1932gittertheorie} added to a learned radial function. The embedding energy is modeled by a neural network, $\NNemb$, which takes as input a vector of learned radial densities $\vec\rho_i$, as in the embedded-atom method~\cite{daw1984embedded,finnis1984simple}. Bond angles are incorporated through the quantities $\vec I_i$ and $\vec D_i$, which depend on the angles formed between two and three neighbors of atom $i$, respectively~\cite{baskes1992modified,zhang2019embedded,shapeev2016moment,drautz2019atomic}. These quantities are normalized by the coordination number of the atom: $\nu_i=\sum_j\fcut(r_{ij})$. 

Spins of the neighboring atoms are modeled using a magnetic density derived from learned radial functions $\zeta_k$,
\begin{equation}
q_{i,k}=\frac{1}{\nu_i+1}\sum_{j}\sigma_j\,\fcut(r_{ij})\,\zeta_k(r_{ij};Z_j).
\label{eq:q}
\end{equation}
The angular network receives these densities as the products $\sigma_i q_{i,k}$ and $q_{i,k}^2$. The first is related to the spin-dependent symmetry functions described in Ref.~\cite{eckhoff2021high}. Defining $\vec\xi_i=[\vec I_i,\vec D_i,\sigma_i\vec q_i,\vec q_i^{\,2}]$, the angular energy of atom $i$ is given by
\begin{equation}
\varepsilon^{\rm ang}_i=w(\nu_i)\big[\NNang(\vec\rho_i,\vec h_{Z_i},\nu_i,\vec\xi_i)-\NNang(\vec\rho_i,\vec h_{Z_i},\nu_i,\vec 0)\big],
\label{eq:Eang}
\end{equation}
where $\NNang$ is the angular network. The factor $w(\nu)$ smoothly transitions from 1 to 0~\cite{perlin2002improving} when the coordination number falls below the values present in the data. The sum of $\varepsilon^{\rm ang}_i$ over all atoms yields the two angular terms in Eq.~(\ref{eq:total}): $E^{\text{ang,non-mag}}$, which is its value with every spin set to zero, and $E^{\text{ang,mag}}$, which is the remainder. 

The Heisenberg term is given by 
\begin{equation}
E^{\rm H}=\tfrac12\sum_{i}\sum_{j\neq i}\fcut(r_{ij})\,J_{Z_iZ_j}
(r_{ij})\,\sigma_i\sigma_j,
\end{equation}
where a negative $J$ favors parallel spins. The exchange $J_{Z_iZ_j}(r)$ is a learned radial function, as explained in Ref.~\cite{ma2008large}. Its coefficients are determined by a second vector of learned parameters specific to each element. Forces and the virial are computed via automatic differentiation~\cite{paszke2019pytorch}. Supplementary Notes~4 and 5 provide all relevant expressions, details regarding the networks, and the computational cost of molecular dynamics step.

\paragraph*{Reference data and training}\label{sec:data}
The reference data were computed with spin-polarized DFT within the SIESTA code~\cite{soler2002siesta}, with the Perdew--Burke--Ernzerhof functional revised for solids (PBEsol)~\cite{perdew2008restoring}. The dataset comprises 4,881 configurations of cells containing 2 to 16 atoms. These include every step of the DFT relaxations of SQS cells across the Mn--Ni--Ga composition triangle~\cite{hawthorne2026orbital,felipe_hawthorne_2026_19651126}. Additionally, the dataset also includes relaxations of strained ordered cells, selected where five preliminary models exhibited the largest disagreement~\cite{smith2018less}, as well as the converged configurations of 938 relaxed cells. Of these, 936 configurations form 468 magnetic pairs, each relaxed from both ferromagnetic and antiferromagnetic initial states. Each atom was assigned a spin value of $+1$, $-1$ or 0 based on its Mulliken moment~\cite{mulliken1955electronic} with a threshold of $0.1~\muB$, following the collinear spin coordinates provided in Ref.~\cite{eckhoff2021high}. The parameters were fitted in stages (see Supplementary Notes~4 and 5). The DFT energies of Fig.~\ref{fig:wells}(c) were computed using the same inputs in the 16-atom cell of Ni$_2$MnGa. Supplementary Note~2 presents the errors of SpinEAM on the validation dataset.

\paragraph*{Spin description}\label{sec:md}

In the training data, the spin variables $\sigma_i$ take the values $+1$, $-1$ and 0. In the Monte Carlo simulations, they were represented by real numbers within the interval $[-1,1]$. In the DFT data, only Mn exhibits a large local
  moment (median above $1~\muB$), consistent with previous observations for Heusler alloys~\cite{kubler1983formation}. Therefore, only the Mn spins were sampled. The small moments of Ni and Ga result from the hybridization of their
  states with the Mn 3d states, which differs between majority and minority
  spins~\cite{kubler1983formation,dsouza2014magnetic}. Consequently, their spins were assigned based on the mean spin of the neighboring Mn atoms, using a linear rule fitted to the DFT data (Supplementary Note~5).

The magnetization was calculated as the absolute value of the net moment per atom, $\bar m=\frac1N\sum_i m_{Z_i}\sigma_i$, where $m_Z$ is the median DFT moment of element $Z$ (Supplementary Note~5).

The DeePMD potential without spins~\cite{zhang2018deep,wang2018deepmdkit} was fitted to the training data of SpinEAM. Since a potential without spins assigns a single energy value to each geometry, only the lowest-energy magnetic configuration was retained for each geometry, and the energy differences within the groups were not used (Supplementary Note~3).

\paragraph*{Energy as a function of $c/a$}

The energies as a function of $c/a$ were computed at zero temperature with the atoms placed on their ideal sites, in the 16-atom cell of Ni$_2$MnGa and in the SQS of Mn$_2$NiGa, whose construction is described in Supplementary Note~2. At each $c/a$ ratio, the volume was relaxed. The Mn spins were held fixed, and the spins of Ni and Ga were assigned according to the specified rule for each cell.
\paragraph*{Spin--lattice simulations}
Blocks of 500 steps of 1~fs of Langevin dynamics at fixed spins alternated with eight Metropolis sweeps of the Mn spins~\cite{metropolis1953equation}. In each trial move, the spin of one Mn atom was either reversed or changed by a random step within the interval $[-1,1]$. The spins of the neighboring Ni and Ga atoms were then updated, and the move was accepted or rejected based on the total energy change (Supplementary Note~5).
The dynamics evolved the atoms and all six cell components at zero pressure, with time constants of 100~fs for the thermostat and 500~fs for the cell~\cite{leimkuhler2013robust,quigley2004langevin}. Each simulation was performed once, at a heating rate of 0.5~K/ps. Transition temperatures were identified by peaks in the heat capacity (Supplementary Note~3).


The simulations of Mn$_3$Ni$_3$Ga$_2$ started with the Mn moments on the shared sublattices oriented antiparallel to those on the Mn sublattice.

\paragraph*{Phonons}

Phonons were computed using finite displacements~\cite{parlinski1997first} of $\pm0.01$~\AA. For the elemental metals, we used the Atomic Simulation Environment~\cite{larsen2017atomic} with supercells having minimum dimensions of 18~\AA, at the experimental lattice parameters. For the Heusler alloys, we used supercells of $8\times8\times8$ conventional cells, with atoms placed on their ideal sites and at the experimental lattice parameters. These are 5.82~\AA\ for cubic Ni$_2$MnGa~\cite{webster1984magnetic,martynov1992crystal} and 5.937~\AA\ for cubic Mn$_2$NiGa~\cite{brown2010atomic}. For the martensites, the lattice parameters are $a=5.52$ and $c=6.44$~\AA\ for Ni$_2$MnGa~\cite{martynov1992crystal}, and $a=5.50$ and $c=6.77$~\AA\ for Mn$_2$NiGa~\cite{brown2010atomic}. For Mn$_2$NiGa, the supercell was constructed by repeating a 1,024-atom SQS twice along each axis.

For the cubic phases, the force constants were averaged over four spin configurations obtained from Monte Carlo simulations at 900~K, following the approach used for paramagnetic iron~\cite{kormann2012atomic}. For the martensites, we used ordered spin configurations: all Mn spins parallel in Ni$_2$MnGa, whereas the spins on the shared sublattices were antiparallel in Mn$_2$NiGa. The resulting force constants were then averaged onto the four-atom primitive cell of the Heusler structure, using the average atomic mass for each site. For MACE calculations, we used $4\times4\times4$ supercells. The phonon dispersions were obtained with phonopy~\cite{togo2015first}.



\section*{Data availability}
The input and output files of the DFT calculations made for this work are available on NOMAD~\cite{nomad_spineam}.

\subsection*{Acknowledgements}
The authors thank CAPES (grant 88887.155272/2025-00) for financial support. The authors acknowledge the computing resources of the Center for Computing in Engineering and Sciences at Unicamp, made available under FAPESP grant 2013/08293-7, of the HPC cluster Coaraci, made available under FAPESP grant 2019/17874-0, and of the SDumont cluster of the Laborat\'orio Nacional de Computa\c{c}\~ao Cient\'ifica (LNCC), made available under the SINAPAD/2014 project 01.14.192.00. The authors also acknowledge the computing time on the high-performance computer Lise at the NHR Center NHR@ZIB, which is jointly supported by the Federal Ministry of Research, Technology and Space and the state governments participating in the NHR (\url{www.nhr-verein.de}).

\section*{Competing interests}
The authors declare no competing interests. 
\bibliographystyle{naturemag}
\bibliography{References}

\end{document}